# Atomic scale structure and thermal stability of Ge-Bi-S and Ge-Bi-Sb-S glasses

I. Pethes[1,*], Y. Ghandaoui[2], D. Zalka[3], S. Michalik[4], T. Honda[5], L. Pusztai[1,6], I. Harsányi[1], R. Chahal[2], P. Lucas[7], V. Nazabal[2], P. Jóvári[1]

[1]HUN-REN Wigner Research Centre for Physics, Institute for Solid State Physics and Optics, Konkoly Thege út 29–33., H-1121 Budapest, Hungary

[2]Université de Rennes, CNRS, ISCR (Institut des Sciences Chimiques de Rennes) – UMR 6226, F-35000 Rennes, France

[3]European Synchrotron Radiation Facility, 71 avenue des Martyrs, CS 40220, 38043 Grenoble Cedex 9, France

[4]Diamond Light Source Harwell Science and Innovation Campus, Didcot, Oxfordshire, OX11 0DE, UK

[5]Institute of Materials Structure Science, High Energy Accelerator Research Organization (KEK), Tokai, Ibaraki 319-1106, Japan

[6]International Research Organization for Advanced Science and Technology (IROAST), Kumamoto University, Kumamoto 860-8555, Japan

[7]Department of Materials Science and Engineering, The University of Arizona, Tucson, AZ 85721, USA

## Abstract

The structure of Ge-Bi-S and Ge-Bi-Sb-S glasses with 6 – 17 at. % Bi content was investigated by neutron diffraction, X-ray diffraction, and extended X-ray absorption spectroscopy (EXAFS) at the Ge, and Sb K-edges, and Bi $L_3$-edge complemented by Raman spectroscopy and thermal analysis. The diffraction and EXAFS data sets were fitted using the reverse Monte Carlo method. The resulting large-scale structural models were analyzed to determine short-range order parameters. The investigated glasses are chemically ordered: the experimental data can be fitted by models in which Ge, Bi, and Sb atoms have only S neighbors (and S-S bonds are present only in S-rich glasses). The constituent elements mostly follow the

[*] Corresponding author. E-mail address: pethes.ildiko@wigner.hun-ren.hu

8 – $N$ rule, Ge, Bi, Sb, and S atoms have 4, 3, 3, and 2 nearest neighbors, respectively. Additional correlations at 2.8 – 3.3 Å originating most probably from long Bi-S pairs were also detected.

## 1. Introduction

Bismuth was introduced into chalcogenide (Ch) glasses in the late 1960s, with the study of bismuth-selenide (Bi-Se) films [1]. Chalcogenide glasses are normally p-type semiconductors, but Bi-containing compositions were soon found to deviate from this rule: with increasing Bi content, the conduction switches from p-type to n-type [2]. Binary Bi-Ch compounds (Ch = S, Se, Te) can be vitrified only as thin films. Bulk glasses therefore require network formers, namely germanium (Ge), or Ge together with antimony (Sb), which leads to Ge-Bi-Ch or Ge-Sb-Bi-Ch glasses. These also display n-type conductivity (e.g., [3, 4]).

The origin of this unusual behavior has been debated at length, and it has given rise to several competing models of the local environment of Bi (see, e.g., [5 – 7], or the review paper of Vautier [8] and references therein). The models differ on two points: the first is the charge of Bi atoms, considered either to be positive (e.g., in Refs. [9 – 12]) or negative (see, e.g., [3, 4]); the second is its coordination number of Bi ($N_{Bi}$), proposed to be 2 [4], 3 [10, 12], 4 [9, 11], or 6 [3]. This latter number comes from crystalline phases of $Bi_2Se_3$ or $Bi_2Te_3$, in which the Bi atoms are octahedrally coordinated by six chalcogen atoms [13, 14]. In crystalline $Bi_2S_3$, by contrast, each Bi atom has three short bonds to S atoms [15]. Ge-Bi-S glasses were first reported in 1976 [16]. Similarly to Ge-Bi-Se glasses ([17]), increasing the Bi content of Ge-Bi-S glasses changes the conduction from p-type to n-type [9]. In the case of $Ge_{20}Bi_xCh_{80-x}$ glasses, the transition occurs at $x$ around 9-10 for Ch = Se [3] and at $x$ = 7 for Ch = S [18].

The structure of chalcogenide glasses can be described essentially as a covalently bonded network. In Ge-Ch and Ge-M-Ch glasses, where M is an element of group 15 of the periodic table (e. g., As, Sb, and also Bi), the total coordination number of the elements ($N_i$) usually follows the so-called 8-N or Mott-rule [19]: $N_i = 8 - N$, where $N$ is the number of valence electrons of the atom. Accordingly, $N_{\mathrm{Ge}} = 4$, $N_{\mathrm{M}} = 3$, and $N_{\mathrm{Ch}} = 2$. This behavior has been observed, e.g., in GeAsS(Se) [20], Ge-Sb-Te [21, 22], Ge-Sb-Se [23], or Ge-As-Te [24] glasses, although exceptions also exist (e.g., $\mathrm{Ge}_{2x}\mathrm{Sb}_x\mathrm{S}_{100-3x}$ glasses [25]).

According to the chemically ordered network model (CONM [26]), bond preferences follow the strength of the covalent bonds. Bonds between chalcogen and non-chalcogen (non-Ch) atoms (Ge-Ch and M-Ch bonds) are favored, while homonuclear (Ch – Ch and non-Ch – non-Ch) bonds are avoided by the glass system. In a stoichiometric composition, the number of Ch atoms is just enough to satisfy the Mott-rule for all elements of the glass, and only Ch – non-Ch bonds are present. In Ch-rich glasses, the excess Ch atoms form Ch-Ch bonds, while in Ch-deficient compositions ($x > 33.3$ in the binary case), non-Ch – non-Ch bonds are needed to fulfill the Mott-rule.

In Ch-rich Ge-Ch glasses, the structure is built up of $\mathrm{GeCh}_{4/2}$ tetrahedra and Ch-Ch chains. Bi atoms are incorporated into this matrix, e.g., by cross-linking the Ch chains [4], or by forming $\mathrm{BiCh}_{3/2}$ or $\mathrm{Bi}_2\mathrm{Ch}_{3/2}$ units [9]. Based on the strength of the covalent bonds, Bi-Ch bonds are preferred over Ge-Bi or Bi-Bi bonds, the latter are unlikely and are expected only in Ch-deficient compositions.

Early studies of Ge-Bi-S glasses addressed crystallization, conductivity, and optical properties. Direct structural investigations were published in 1986 and 1987 [27, 28]. Using EXAFS measurements at the Bi $\mathrm{L}_3$ edge, the authors found that the Bi atoms are threefold coordinated over the whole composition range studied, with no evidence of four- or sixfold coordination. The Bi-S distance (2.51 Å – 2.57 Å) was concentration-dependent and shorter than the corresponding crystallographic value, and Ge-Bi and Bi-Bi bonds were considered unlikely.

Based on Raman measurements, a coordination number $N_{\mathrm{Bi}} = 3$ with positively charged Bi atoms was suggested, while negatively charged and sixfold coordinated Bi atoms were considered unlikely [12]. Subsequent Raman studies supported the occurrence of $\mathrm{BiS}_{3/2}$ units by [29] and polarized Raman measurements revealed $\mathrm{GeS}_{4/2}$ and $\mathrm{BiS}_{3/2}$ units [30]. The latter authors also reported that at higher Bi concentrations, the Bi-S bond becomes more ionic and longer, which they connected to the observed spectral changes.

X-ray absorption studies performed at Ge K-edge showed that the environment of Ge atoms is similar to that of $GeS_2$ glass, with no Ge-Bi bonds [31, 32]. X-ray diffraction measurements on $Ge_{1-x}Bi_xS_2$ ($0 \leq x \leq 0.5$) glasses were first performed in 1995 [33]. At low Bi concentrations, mainly corner-sharing $GeS_{4/2}$ tetrahedra were observed, with Ge-S bond distances around 2.24 Å. With increasing Bi content, a new coordination sphere appeared around 2.75 Å, which originates from Bi-S distances. The data were best described by a model in which Ge and Bi atoms have four and three S neighbors, respectively. The corner-sharing $BiS_{3/2}$ units form a statistical mixture with $GeS_{4/2}$ tetrahedra through Ge-S-Bi bridges.

In the 2000s, XPS measurements were also performed on these systems [34]. These confirmed that Bi primarily bonds with S, while Ge-Bi bonding is unlikely. In 2001, EXAFS measurements performed at the Ge K and Bi $L_3$ edges [35] identified four S atoms around Ge ($GeS_{4/2}$ tetrahedra, absence of Ge-Ge and Ge-Bi bonds) and four S atoms around Bi. The discrepancy with the earlier measurement [27] was explained by the method of data evaluation.

$(GeS)_{1-x}Bi_x$ films ($0 \leq x \leq 0.15$) were also studied by electron diffraction [36]. The authors found that the data can be best fitted by a model in which the Bi atoms have triple coordination forming pyramidal type $BiS_{3/2}$ units connected to each other or to the atoms of the main GeS matrix through sulfur atoms.

To our knowledge, no direct structural measurements of Ge-Bi-S glasses have been reported since 2014, and the uncertainties outlined above have not been satisfactorily resolved. Meanwhile, owing to their optical properties, these glasses remain the subject of research in particularly as promising arsenic-free materials for infrared photonics [37].

They combine a wide infrared transparency window, high refractive indices, strong optical nonlinearities, and compositional flexibility, which make them attractive for infrared optics, optical fibers, nonlinear photonic devices, and integrated photonic circuits [37, 38]. Incorporating Bi into the Ge-S network increases the refractive index and the electrical conductivity while reducing the optical band gap, offering an efficient means of tailoring the optical response [9, 12, 39]. Nevertheless, the relationship between the atomic-scale structure and the macroscopic properties is still not fully understood. In particular, the local environment of Bi atoms and its role in the optical and electronic behavior of the glass network remain debated [7, 9, 40].

The aim of this work is to investigate the structure of Ge-Bi-S and Ge-Bi-Sb-S glasses. While previous attempts at providing structural information about this three-component system were all based on a single technique, in this work we used the RMC method [41] to construct models combining data from neutron diffraction, X-ray diffraction, and EXAFS (Ge and Sb K edge, Bi $L_3$ edge) measurements. From the resulting model configurations, we investigated the short-range order parameters of both glass systems: preferred bond types, coordination numbers, bond lengths.

## 2. Experimental

### *2.1 Sample preparation*

Bulk Ge-Bi-S and Ge-Bi-Sb-S glasses were prepared by the conventional melt-quenching technique from high-purity elemental Ge, Bi, Sb, and S (purity ≥ 99.999 wt.%). Amounts of the constituent elements were weighed according to the nominal compositions and loaded into cleaned and dried silica ampoules. The ampoules were evacuated to a residual pressure of approximately $\sim 5.10^{-4}$ mbar and sealed under vacuum. The ampoules were heated in a rocking furnace to 950 °C for 6h, above the liquidus, to homogenize the melt, and then quenched in water. The glasses were annealed for 6h at 10°C below the glass transition temperature, to relieve internal stresses, and slowly cooled to room temperature.

The chemical composition of the films was determined via energy dispersive X-ray spectroscopy (EDX) analysis, using a JSM-IT300-LV scanning electron microscope (SEM) at an accelerating voltage of 10 kV. The analyses were realized using the L emission lines for Ge and Sb elements, M line for bismuth, and K line for sulfur with a measurement uncertainty of ±1 at.%. The mass density ($\rho$) of the bulk chalcogenide glasses was measured by the Archimedes method in distilled water at room temperature, with an uncertainty of ±0.02 g $cm^{-3}$. The investigated compositions and their densities are listed in Table 1.

The amorphous nature of the glasses was verified by X-ray diffraction (XRD) using Cu $K\alpha_1$ radiation ($\lambda$ = 1.5406 Å) on polished bulk samples. Diffraction patterns were recorded over an appropriate angular range covering the principal scattering features of chalcogenide glasses. No crystalline phase was detected in any sample, which confirmed their suitability for the subsequent neutron diffraction, high-energy X-ray diffraction and EXAFS measurements.

### *2.2 Thermal analysis*

The thermal properties of the synthesized glasses were investigated by differential scanning calorimetry (DSC, TA instruments Q20 calorimeter), in the temperature range of 50-400°C. Measurements were performed on powdered samples heated from room temperature under a flowing nitrogen atmosphere. A series of cooling and heating rates (from 8°C/min to 30°C/min) were employed to determine the calorimetric fragility of the prepared sulfide glasses, while a heating rate of 10°C/min was used as a standard rate to measure $T_g$, as it is commonly adopted for thermal analysis of glassy materials. The glass transition temperature ($T_g$) was determined as the onset of the endothermic step observed in the DSC thermograms.

The dependence of $T_g$ on the heating rate ($\beta$) was analyzed using the Moynihan method to determine the apparent activation energy ($E_a$) for enthalpy relaxation [42]:

$$\ln \beta = \frac{-E_a}{R T_g} + C \tag{1}$$

where $\beta$ is the heating rate, R is the universal gas constant, and C is a constant. The activation energy was obtained from the slope of the linear dependence of ($\ln \beta$) on ($1/T_g$).

The fragility index ($m$) of each glass composition was subsequently calculated from the activation energies obtained according to [43]:

$$m = \frac{E_a}{R T_g \ln 10} \tag{2}$$

The temperature dependence of viscosity was then estimated using the Mauro-Yue-Ellison-Gupta-Allan (MYEGA) model [44, 45], assuming a high-temperature viscosity limit of $\log \eta_\infty = -3.3$, as commonly adopted for chalcogenide melts [46, 47].

$$\log \eta (T) = \log \eta_\infty + (12 - \log \eta_\infty) \frac{T_g}{T} \times \exp \left[ \left( \frac{m}{12 - \log \eta_\infty} - 1 \right) \left( \frac{T_g}{T} - 1 \right) \right] \tag{3}$$

where $T_g$ is the glass transition temperature, and $m$ is the fragility index. The thermal parameters derived from the DSC measurements were used to evaluate the relaxation behavior, fragility, and thermal stability of the Ge-Bi-S and Ge-Bi-Sb-S glasses and to establish correlations with their atomic-scale structure.

## *2.3 Raman spectroscopy*

The structure of the Ge-Bi-S and Ge-Bi-Sb-S glasses was investigated by Raman spectroscopy. Raman spectra were recorded at room temperature using a LabRAM HR Evolution μ-Raman spectrometer (Horiba Scientific) equipped with an 800 mm focal length monochromator, a 785 nm excitation laser, and an Olympus x100 microscope objective. The measurements were performed in backscattering geometry directly on polished glass samples. To avoid laser-induced heating and structural modifications of the glasses, the incident laser power was carefully controlled using neutral density filters. Several spectra were collected at different positions on each sample to verify their homogeneity and reproducibility. The measured spectra were corrected for temperature-dependent effects by calculating the reduced Raman intensity using the Bose population factor and the Shuker–Gammon formalism [48]. Following the correction procedure, all spectra were normalized to their maximum intensity to facilitate comparison between compositions. Raman spectroscopy was employed to identify the principal structural units present in the glass network and to assess the influence of Bi and Sb incorporation on the local structure of the Ge-S framework.

### *2.4 Neutron diffraction experiments*

Neutron diffraction data were collected on the NOVA diffractometer [49] of the 500 kW spallation neutron source of J-PARC, Japan. Powder samples were filled into thin-walled V-Ni null scattering alloy containers with 6 mm diameter. Each sample was measured for six hours. Raw intensities were corrected for empty instrument background, scattering from the sample holder, multiple scattering, and absorption.

### *2.5 X-ray diffraction measurements*

Total X-ray scattering measurements were performed on I12-JEEP beamline [50] at Diamond Light Source, UK. Powdered samples were filled into thin-walled capillaries with ~ 2.0 mm diameter. Data were collected in transmission mode using a flat panel detector (PILATUS 2M CdTe) at a sample-to-detector distance of 282.2 mm. In total, 6 two-dimensional diffraction patterns were collected and averaged per one sample. The exposure time for a single diffraction shot was 10 seconds. The X-ray beam energy and size were 87.237 keV and $0.3 \times 0.3$ $mm^2$, respectively. Furthermore, an empty capillary was measured at the same conditions as the samples to obtain a background signal, later subtracted from sample measurements. The precise X-ray energy and experimental geometry (a sample-detector distance, direct beam position, detector tilt) were determined by measuring a $CeO_2$ NIST standard sample. 2D diffraction images were azimuthally integrated by the DAWN software [51] to get intensity curves, $I(Q)$, as a function of the wave-vector transfer, $Q$, defined by $Q = 4\pi\sin(\theta/2)/\lambda$. $\theta$ and $\lambda$ stand for the scattering angle and the X-ray wavelength, respectively. The integrated raw data $I(Q)$ were corrected for background scattering, self-absorption, fluorescence, and Compton scattering. The structure factor ($S(Q)$) was obtained by normalizing the corrected intensities following the Faber-Ziman approach [52].

## *2.6 EXAFS measurements*

Extended X-ray absorption fine structure (EXAFS) measurements were carried out at the Ge K-edge (11 103 eV) on the BM23 beamline of the European Synchrotron Radiation Facility (ESRF, Grenoble, France) during beamtime IH-MA-728. Sb K-edge (30 491 eV) XAS measurements were performed on the ID24-DCM beamline of the ESRF within beamtime BLC-16685.

For measuring Ge K-edge in transmission mode, the incident X-ray energies were selected using a Si(111) double-crystal monochromator, and harmonic rejection was achieved with a double mirror equipped with Si stripes. The incident beam ionization chamber (I0) was filled with 0.111 bar(a) Ar and complemented with He up to a total pressure of 2 bar(a), while the transmission ionization chambers (I1 and I2) were filled with 0.6 bar(a) Ar and topped up with He to 2 bar(a). All ionization chambers had an effective length of 30 cm and were operated at a high voltage of 1 kV.

At ID24-DCM, the storage ring was operated in a 16-bunch top-up filling mode with a nominal beam current of 75 mA. Synchrotron radiation was produced by the U32a undulator, delivering adequate photon flux in the high-energy range required for Sb K-edge measurements in transmission mode. Suppression of higher-order harmonics was achieved using a pair of Rh-coated reflective mirrors. Energy selection and scanning were carried out with a fixed-exit monochromator equipped with Si(311) crystal optics, operated in continuous-scan mode with dynamic adjustment of the undulator gap to maintain energy matching throughout the acquisition.

The transmitted X-ray intensity was monitored using a set of three ionization chambers (OKEN) biased at 3 kV and filled with nitrogen at a pressure of 1 bar(a).

For sample preparation, the materials were mechanically pulverized in an agate mortar and passed through a 30 µm analytical sieve. The powders were subsequently blended with cellulose and compacted into self-supporting pellets of 5 mm diameter. The sample loading required to obtain an appropriate absorption edge step was calculated using the XAFSmass software package [53].

Bi $L_3$-edge EXAFS data were collected in transmission mode at beamline P65 of the Petra III source in Hamburg, Germany. The radiation of the undulator source was monochromatized by a Si(111) double crystal monochromator. Powdered samples were mixed with polyethylene glycol and pressed into pellets. The absorption step of the pellets at the edge was about 1. Intensities before and after the sample as well as after a Bi reference were recorded by ionization chambers.

Spectra were merged and converted to $\chi(k)$ curves by the Viper program [54]. Raw $\chi(k)$ curves were weighted with $k^3$ and back-transformed using a rectangular window (over the 1.3 – 2.3 Å, 1.1 – 2.5 Å, and 1.4 – 2.6 Å range for Ge, Bi, and Sb, respectively).

## 3. Reverse Monte Carlo simulations

### *3.1 Reverse Monte Carlo method*

The reverse Monte Carlo (RMC) method [41] allows the generation of structural models that are simultaneously consistent with different experimental datasets. During the simulation, the differences between the experimental and model curves are minimized by randomly moving the particles. Finally, a particle configuration is obtained that is compatible with all the experimental datasets within their experimental error. Further physical and chemical properties, such as density or preferred coordination numbers, can also be built in the models. From the obtained configurations, partial pair correlation functions (PPCF, $g_{ij}(r)$) and short-range order parameters (average coordination numbers, nearest neighbor distances, angle distributions, etc.) can be calculated.

The partial structure factors ($S_{ij}(Q)$) are calculated from the PPCFs by Eq. (4):

$$S_{ij}(Q)-1=\frac{4\pi\rho}{Q}\int_0^\infty r\left(g_{ij}(r)-1\right)\sin(Qr)\,\mathrm{d}r. \tag{4}$$

Here, $Q$ is the amplitude of the scattering vector, and $\rho_0$ is the average number density. The ND and XRD total structure factors are expressed with the partial structure factors as:

$$S(Q)=\sum_{i\le j} w_{ij}^{\mathrm{N,X}}(Q)S_{ij}(Q), \tag{5}$$

where $w_{ij}^{\mathrm{N,X}}$ denotes the neutron and X-ray weights:

$$w_{ij}^{\mathrm{N}}=(2-\delta_{ij})\frac{c_i c_j b_i b_j}{\sum_{ij} c_i c_j b_i b_j} \tag{6}$$

and

$$w_{ij}^{\mathrm{X}}(Q)=(2-\delta_{ij})\frac{c_i c_j f_i(Q) f_j(Q)}{\sum_{ij} c_i c_j f_i(Q) f_j(Q)}, \tag{7}$$

where $b_i$ is the coherent neutron scattering length, $\delta_{ij}$ is the Kronecker delta, and $f_i(Q)$ is the atomic form factor. The weights of the different samples are shown in Figs. 1, 2.

The relation of the EXAFS signal as a function of the wavenumber, $k$, of the photoelectron ($\chi(k)$) to the PPCFs is:

$$\chi_i(k)=\sum_j 4\pi\rho_0 c_j \int_0^R r^2 \gamma_{ij}(k,r) g_{ij}(r)\,\mathrm{d}r \quad . \tag{8}$$

Here, $i$ refers to the absorber atom, $\gamma_{ij}(k,r)$ is the photoelectron backscattering matrix, which gives the $k$-space contribution of a $j$-type backscatterer at distance $r$ from the absorber atom.

### *3.2 Reverse Monte Carlo simulations*

The RMC++ code was used here [55] (version 2023.2) to fit the neutron and X-ray diffraction structure factors and the EXAFS data sets. The fitted datasets corresponding to each composition are summarized in Table 1. The EXAFS backscattering coefficients were calculated by the FEFF8.4 program [56]. The $E_0$ correction option of the RMC code was used to correct the uncertainties of the edge positions. Cubic simulation boxes were used, which contained 20 000 atoms. Initial configurations were obtained by placing the atoms randomly in the box and moving them around to fulfill the cutoff requirements. The minimum interatomic distances (cutoffs) were at first estimated to be 90% of the sum of the corresponding atomic radii [57]; the final values are shown in Table 2. The Bi-S, Ge-S, and Sb-S pairs were always allowed; the S-S bonds were only allowed in the $Ge_{22}Bi_6S_{72}$ and $Ge_{20}Bi_{12}S_{68}$ glasses. The non-Ch – non-Ch pairs were (mostly) forbidden, using cutoff values (with 0.3 – 0.4 Å) higher than their expected bond distances. The real space bin size was 0.1 Å in the presented simulations.

Some ‘background’ coordination constraints were always used to eliminate unphysically low or high coordination numbers (Ge: 0, 1, 2, ≥ 6; Bi, Sb: 0, 1, ≥ 6; S: 0, ≥ 4).

In case of allowed S-S bonds ($Ge_{22}Bi_6S_{72}$ and $Ge_{20}Bi_{12}S_{68}$), the first peaks of the S-S and Ge-S partial pair correlation functions cannot be resolved without using special constraints. To facilitate the separation of the peaks, S-S bonds were forbidden in the 2.15 – 2.95 Å region.

Different test models were classified according to their ‘goodness-of-fit’ ($R$-factor) values:

$$R = \frac{\sqrt{\sum_i \left(S_{\text{mod}}(Q_i) - S_{\text{exp}}(Q_i)\right)^2}}{\sqrt{\sum_i S_{\text{exp}}^2(Q_i)}}. \tag{9}$$

Here ‘mod’ denotes the model and ‘exp’ the experimental curves, while $Q_i$ are the experimental points. A similar expression is valid for the EXAFS curves.

The average (partial) coordination numbers ($N_{ij}$) were calculated by integrating the partial pair correlation functions up to the first minimum ($r_{\text{min}}$):

$$N_{ij} = 4\pi r^2 \rho_0 c_j \int_0^{r_{\text{min}}} g_{ij}(r) \, \mathrm{d}r \tag{10}$$

where $\rho_0$ is the average density, $c_j$ is the concentration of the $j^{\text{th}}$ element.

During the evaluation of the validity of the Mott-rule, coordination constraints were applied to force the atoms under investigation to have a given number of neighbors, and at least 95% of the atoms had to meet the requirement. (During such runs, the Ge, Bi, Sb, and S atoms had to have 4, 3, 3, and 2 neighbors, respectively.)

## 4. Results

## *4.1 Thermal analysis*

The glass transition temperatures ($T_g$), measured at a standard rate of 10 °C $min^{-1}$, increase with Bi content in the Ge-Bi-S series, from 267 °C for $Ge_{22}Bi_6S_{72}$ to 290 °C for $Ge_{20}Bi_{12}S_{68}$ and 292 °C for $Ge_{20}Bi_{17}S_{63}$. The quaternary glass $Ge_{21}Bi_6Sb_{10}S_{63}$ has a $T_g$ of 286 °C, whereas the Bi-free $Ge_{21}Sb_{11}S_{68}$ reference glass has the lowest $T_g$ of the series (261 °C) (Table 3). These values are consistent with a highly connected network in which Bi, like Sb or As, acts as an element with intermediate coordination of three [58]. The temperature dependence of viscosity was calculated using the MYEGA model [45], based on the experimentally determined $T_g$ values and fragility indices ($m$) derived from differential scanning calorimetry measurements. The resulting viscosity curves are presented in Fig. 3 and compared with the reference selenium (Se) glass curve, taken from Ref. [59], which represents an archetypal fragile chalcogenide glass-forming system ($m$ = 52) [59].

All investigated compositions exhibit the characteristic non-Arrhenius behavior of chalcogenide glass-forming liquids. The differences in curvature of the viscosity plots reflect large variations in fragility, i.e. in the temperature dependence of viscosity near $T_g$. In the Ge-Bi-S series, fragility evolves non-monotonically with Bi content. Increasing Bi from 6 to 12 at.% raises $m$ from 30.76 to 36.63, so that $Ge_{20}Bi_{12}S_{68}$ is the most fragile composition, with the most curved viscosity plot but still significantly stronger than Se. A further increase to 17 at.% Bi lowers m to 18.77, which indicates the smallest deviation from Arrhenius behavior and a weak temperature dependence of relaxation near $T_g$. The $Ge_{22}Bi_6S_{72}$ and $Ge_{21}Bi_6Sb_{10}S_{63}$ glasses show an intermediate behavior between these two extremes. The $Ge_{22}Bi_6S_{72}$ ($m$ = 30.76) and the quaternary glass $Ge_{21}Bi_6Sb_{10}S_{63}$ ($m$ = 25.50) display values that are in line with similar ternary sulfide glasses [58]. Relative to $Ge_{22}Bi_6S_{72}$, the replacement of S, mainly, by Sb in the quaternary glass lowers $m$ by about 5 and raises $T_g$ by 19 °C. In Ge-As-S glasses, fragility was found to correlate more closely with the departure from stoichiometry (excess or deficiency of sulfur) than with the mean coordination number [58]. A similar trend is observed: the strongest liquids, $Ge_{20}Bi_{17}S_{63}$ and $Ge_{21}Bi_6Sb_{10}S_{63}$, are the closest to stoichiometry (slight sulfur deficiency), whereas the sulfur-rich compositions are more fragile. $Ge_{20}Bi_{17}S_{63}$ thus behaves like an optimally coordinated network former, whereas $Ge_{20}Bi_{12}S_{68}$ is more similar to fragile sulfides with significant fractions of flexible bridging S-S chains [58]. The trend is not strictly monotonic. The glass $Ge_{20}Bi_{12}S_{68}$ is more fragile than the more sulfur-rich $Ge_{22}Bi_6S_{72}$. The Bi-free glass $Ge_{21}Sb_{11}S_{68}$, with a sulfur excess comparable to that of $Ge_{20}Bi_{12}S_{68}$ and almost the same mean coordination number (2.53 and 2.52, respectively), is much stronger ($m$ = 21.6 against 36.6). Stoichiometry and mean coordination therefore do not account for the fragility alone, and the nature of the cation, i.e. the local Bi–S environment, also contributes. This non-monotonic evolution of $m$ suggests that the structural role of Bi changes with composition. At low and intermediate contents (6-12 at.%), Bi appears to disrupt the network, which increases $m$, whereas at 17 at.% it seems increasingly integrated through extended Bi-S bonding, which stabilizes the structure and lowers $m$, i.e. reduces the temperature dependence of the viscosity near $T_g$. The proximity of $Ge_{20}Bi_{17}S_{63}$ to the strong-liquid regime therefore provides a first indication of a significant structural reorganization of the Ge-Bi-S network, a hypothesis examined below with the diffraction, EXAFS and Reverse Monte Carlo results.

## *4.2 Raman spectroscopy analysis*

The reduced Raman spectra of the $Ge_{22}Bi_6S_{72}$, $Ge_{20}Bi_{12}S_{68}$, $Ge_{20}Bi_{17}S_{63}$, $Ge_{21}Bi_6Sb_{10}S_{63}$ and Bi-free $Ge_{21}Sb_{11}S_{68}$ glasses are shown in Fig. 4.

All spectra are dominated by a broad envelope between ~200 and 400 $cm^{-1}$. The bands are broad and unresolved, as expected for a distribution of bond angles and tetrahedral linkages in a glass, and no sharp peaks of crystalline phases are observed, in agreement with the absence of Bragg peaks in the X-ray diffraction patterns.

The strongest band observed for $Ge_{21}Sb_{11}S_{68}$, $Ge_{22}Bi_6S_{72}$, $Ge_{21}Bi_6Sb_{10}S_{63}$, centered near 342 $cm^{-1}$, is attributed to the symmetric stretching ($A_1$) mode of corner-sharing [$GeS_{4/2}$] tetrahedra, which constitute the backbone of the glass network. The shoulder at ~370 $cm^{-1}$ is its companion band ($A_1^c$), commonly assigned to the Ge–S vibration of edge-sharing $[GeS_{4/2}]$ tetrahedra [60, 61]. The weaker bands at ~405 and ~430 $cm^{-1}$ are assigned to the asymmetric stretching mode of the $[GeS_{4/2}]$ tetrahedra and to the vibration of the bridging sulfur in $S_3Ge–S–GeS_3$ units, in which tetrahedra are linked by their corners, respectively [60]. The low-frequency part of the envelope (~225 – 325 $cm^{-1}$) contains the contributions of the $BiS_3$ pyramids at ~266 – 275 $cm^{-1}$ [29] and $SbS_3$ pyramids at ~300 $cm^{-1}$ [62, 63]. In sulfur-rich glasses, tetrahedra are also linked by sulfur dimers, short chains or even rings, generating S-S bonds that give a weak band at ~473–480 $cm^{-1}$ [29, 61]. This band is clearly observed in $Ge_{22}Bi_6S_{72}$, $Ge_{20}Bi_{12}S_{68}$ and in $Ge_{21}Sb_{11}S_{68}$ and less present in $Ge_{20}Bi_{17}S_{63}$, and $Ge_{21}Bi_6Sb_{10}S_{63}$, the glasses closest to stoichiometry, whose networks are therefore built essentially from Ge-S, Bi-S (and Sb-S) bonds, as reported for Ge-Bi-S glasses of similar sulfur content [29].

Significant changes are observed upon increasing the Bi content. From $Ge_{22}Bi_6S_{72}$ to $Ge_{20}Bi_{17}S_{63}$, the relative intensity and shape of the band between ~275 and 342 $cm^{-1}$ evolve progressively, and the spectrum of $Ge_{22}Bi_6S_{72}$ shows a broader envelope with enhanced low-frequency intensity. This reflects a growing contribution of Bi-containing units, i.e. an increasing proportion of Bi-S bonds relative to Ge-S bonds and the greater participation of Bi in the network at high concentration, in agreement with earlier work [29]. In the quaternary $Ge_{21}Bi_6Sb_{10}S_{63}$ glass, a broader feature centered at ~300 $cm^{-1}$ is attributed to $SbS_3$ pyramids [62, 63], whose modes overlap with those of $BiS_3$ units and with the low-frequency tail of the Ge-S band.

Altogether, the spectra show that the glasses consist mainly of $[GeS_{4/2}]$ tetrahedra, whose Ge-S framework is preserved, while Bi and Sb progressively modify the local environment. The presence of S-S bonds in the sulfur-rich glasses and their absence in $Ge_{20}Bi_{17}S_{63}$, the strongest liquid of the series, is consistent with the dependence of fragility on sulfur excess discussed in Section 4.1. These first indications of changes in short-range order are examined quantitatively in the following sections using neutron and X-ray diffraction, EXAFS and Reverse Monte Carlo modelling.

### *4.3 Fit of the experimental data*

Experimental total structure factors ($S^{N}(Q)$ for neutron, and $S^{X}(Q)$ for X-ray diffraction) and filtered, $k^3$-weighted EXAFS curves ($k^3\chi(k)$) are shown in Figs. 5 – 9. Typical model curves obtained in RMC simulations are also shown in these figures.

Several models were tested to determine the necessary pair types and the coordination numbers, which result in appropriate fits of the experimental data. The Ge-S, Bi-S, and (for the $Ge_{21}Bi_6Sb_{10}S_{63}$ glass) Sb-S bonds were always allowed. It was found that the models, in which only the above-mentioned bonds, and in the case of $Ge_{22}Bi_6S_{72}$ and $Ge_{20}Bi_{12}S_{68}$ glasses, S-S bonds are allowed, show good agreement with the experimental data, see Figs. 5 – 9.

The presence of non-Ch – non-Ch bonds was investigated for the slightly S-poor $Ge_{20}Bi_{17}S_{63}$ and $Ge_{21}Bi_6Sb_{10}S_{63}$ glasses. Ge-Ge, Ge-Bi, and Bi-Bi pairs for $Ge_{20}Bi_{17}S_{63}$, the same bonds and Sb-Sb, Ge-Sb, and Bi-Sb pairs for $Ge_{21}Bi_6Sb_{10}S_{63}$ glass were allowed one by one by lowering the corresponding cutoff value below the expected bond distance. It was found that allowing these bonds did not improve the quality of the fits (the $R$-factors) significantly. Moreover, the number of the observed non-Ch – non-Ch pairs in the simulations was small, below the typical uncertainty of the method (which is about 0.3 – 0.4).

In the case of the S-rich samples ($Ge_{22}Bi_6S_{72}$ and $Ge_{20}Bi_{12}S_{68}$ glasses), the simulations were carried out with and without S-S bonds, the S-S cutoff was 1.95 Å, and 2.95 Å in these models, respectively. The quality of the fits for both models is good, slightly better for the model without S-S bonds. However, in the model without S-S bonds, the total coordination number of sulfur atoms is significantly lower than 2 (it was 1.67 for $Ge_{20}Bi_{12}S_{68}$ and 1.39 for $Ge_{22}Bi_6S_{72}$ glass), which seems to be inappropriate. Allowing additional bonds in a model (in this case, it is the S-S bond), usually means higher freedom and results in lower $R$-factors. During the modeling of Ge-Bi-S glasses with S-S pairs, it was observed that S-S and Ge-S bonds cannot be separated without applying additional constraints (both $g_{ij}(r)$ curves have peaks around the same $r$ value, 2.22 Å). This mismatch also causes a too low average coordination number of Ge atoms (significantly lower than 4) and a too high number for the total coordination number of S atoms (considerably higher than 2). Thus, an additional constraint was applied: the presence of the S-S pairs was allowed only around its expected bond distance (2.05 Å [64]), in the 1.95 – 2.15 Å region, and it was forbidden in the 2.15 – 2.95 Å region. Applying this constraint made it possible to separate the S-S and Ge-S curves, and to get more reasonable bond distances and coordination numbers. However, it results in somewhat higher *R*-factors (2% on average), but even so, the quality of the fits is still adequate.

Based on the above, it is concluded that the structure of the investigated glasses can be described by the chemically ordered network model. The model in which only the Ge-S, Bi-S, Sb-S, and, for the S-rich glasses, the S-S bonds are present, is in accordance with the experimental data.

### *4.4 Partial pair correlation functions, coordination numbers, and bond distances*

During the simulation runs detailed in section 4.3, the average coordination numbers of the atoms were not constrained; only some background coordination constraints were used to avoid segregated atoms or too high numbers of nearest neighbors (see section 3.2). These unconstrained models are called ‘free’ hereafter. The partial pair correlation functions calculated from the obtained particle configurations of the free models are shown in Figs. 10, 11. (The curves of different compositions are compared in Fig. 12.)

The Ge-S, Bi-S, Sb-S (in $Ge_{21}Bi_6Sb_{10}S_{63}$), and S-S (in $Ge_{22}Bi_6S_{72}$ and $Ge_{20}Bi_{12}S_{68}$ samples) PPCFs have sharp peaks in the 2 – 3 Å region, determining the first coordination shell of the participant atoms.

The coordination numbers (the number of the nearest neighbors) are calculated by integrating the curves up to the first minimum following the first peaks (see eq. 10). The calculated coordination numbers for the free model are presented in Table 4. The values obtained for the free model are mostly close to Mott’s values.

In a second group of models (constrained models), coordination constraints were used to get $N_{Ge} = 4$, $N_{Bi}=3$, and $N_{Sb} = 3$. In the case of the slightly S-poor $Ge_{20}Bi_{17}S_{63}$, and $Ge_{21}Bi_6Sb_{10}S_{63}$ glasses, where the presence of the S-S pairs was not allowed, the above-mentioned constraints also impose restrictions on the total coordination number of sulfur atoms (since $i$-$j$ and $j$-$i$ coordination numbers are related as $N_{ij} = N_{ji}c_j/c_i$). In the case of the S-rich glasses ($Ge_{22}Bi_6S_{72}$ and $Ge_{20}Bi_{12}S_{68}$), the total coordination number of sulfur atoms was also constrained to get $N_S = 2$.

Forcing the Ge, Bi, Sb, and S atoms to have 4, 3, 3, and 2 neighbors, respectively, has only a slight effect on the quality of the fits. From these simulations, it can be concluded that the investigated Ge-Bi-S and Ge-Bi-Sb-S glasses follow the Mott rule.

The uncertainties of the coordination numbers of unconstrained models were estimated by dedicated simulation runs in which average coordination constraints were applied to increase or decrease the coordination numbers from the experimental values, and the $R$-factors of the obtained fits were compared. (An average increase of the $R$-factors by 10%, or any of the four values (for the four data sets) by 20% was chosen as the acceptance threshold. Data normalization was permitted during calculations but changes greater than 10% were not accepted.) The obtained coordination number ranges are shown in Table 4.

The positions of the first peaks of the PPCFs are collected in Table 5. The average nearest neighbor distances are independent of the compositions within their uncertainties (typically 0.02 – 0.03 Å).

The Ge-S bond distance is around 2.22 – 2.23 Å, which agrees well with previous results in binary Ge-S (see e.g. [65 – 70] and ternary (Ge-Ga-S, e.g. [71, 72], Ge-Sb-S, e.g. [25], Ge-As-S, e.g. [73]) glasses.

The position of the first peak of the $g_{BiS}(r)$ curve is around 2.60 – 2.65 Å, which is significantly longer than the values reported by Elliott and Steel (2.51 – 2.57 Å [27, 28]). In crystalline $Bi_2S_3$ several Bi-S bond distances are present; the shortest ones are 2.58 Å, 2.67 Å, 2.69 Å, and 2.74 Å [15]. The coordination sphere of Bi atoms will be discussed in more detail in the next section.

The Sb-S bond length (2.45 Å) is in good agreement with our previous observation (using a similar method) in Ge-Sb-S [25] and Ge-Ga-Sb-S [74] glasses and what was found in amorphous Sb-S compounds (by EXAFS) [75], but slightly shorter than what was found by ND in Ge-Sb-S glasses (2.48 Å [76]), or in $KSb_5S_8$ glass (2.47 Å by ND, XRD, EXAFS, RMC [77]).

The S-S bond length (2.07 Å) was obtained using constraints and agrees well with previous data (2.05 Å [25, 64]).

It is to be noted that the Raman spectra show the presence of S-S bonds in the slightly S-deficient compositions as well (see above). Unfortunately, S is the weakest scatterer both for X-rays and neutrons therefore the visibility of the S-S nearest neighbor correlations is quite low in diffraction datasets. The estimated upper limit of the S-S coordination number in S-deficient glasses is about 0.3 – 0.4.

## *4.5 The neighborhood of Bi atoms*

The test runs showed that the experimental data can be fitted using a model in which only S atoms are present in the first coordination sphere of Bi atoms. The $g_{\mathrm{BiS}}(r)$ curve exhibits a first peak at around 2.62 – 2.64 Å. The shape of the Bi-S curve is not symmetric; it has a shoulder or a long, broad tail on the right-hand side (at longer Bi-S pair distances). In covalent glasses, the typical $g_{ij}(r)$ shows a minimum close to zero after the first peak, similarly to what can be observed in the $g_{\mathrm{GeS}}(r)$ curves. For $g_{\mathrm{BiS}}(r)$, the first minimum after the first peak is at 2.95 Å; however, $g_{\mathrm{BiS}}(r)$ doesn’t reach zero even at this distance. Some small peaks can also be seen in the 3.0 – 3.3 Å region.

Dedicated simulation runs were carried out to investigate this bond distance region. If the Bi-S bonds were forbidden in this region, the quality of the fits was significantly worse, and the $R$-factors were much higher.

These pair distances can originate from other (forbidden) types of bonds, such as Ge-Ge, Ge-Bi, or Bi-Bi pairs. Ge-Ge distances around 2.9 Å can belong to edge-shared $\mathrm{GeS}_{4/2}$ tetrahedra (see e.g. [65]), which seems to be possible for the S-poor or nearly stoichiometric samples but not expected in the S-rich glasses. Ge-Bi bonds are also not expected in S-rich samples; moreover, Ge-Bi bond distance is expected to be somewhat shorter (around 2.8 – 2.85 Å).

Allowing these bond types has some effect on the shape of the $g_{\mathrm{BiS}}(r)$ curve; the additional small peaks vanish if Ge-Ge or Ge-Bi bonds are allowed in the 2.8 – 3.2 Å region, but the values of $g_{\mathrm{BiS}}(r)$ still do not reach zero. Bi-Bi pairs were not detected even if the cutoff value for this pair was lower than 3 Å. The number of Ge-Ge pairs was negligible, and that of Ge-Bi was also very low, below the uncertainty limit, even for the $Ge_{20}Bi_{17}S_{63}$ glass.

These simulations suggest that some pair correlations must be present in the 3.0 – 3.3 Å region, and most probably they are long Bi-S pair distances.

In crystalline $Bi_2S_3$ two types of Bi sites are present, there are three S atoms at shorter distances, and four S atoms at longer distances around both sites [15]. The shorter Bi-S distances are in the 2.67 – 2.69 Å region for the Bi1 site, and 2.58 Å and 2.74 Å (2x) for the Bi2 site. The longer Bi-S distances are: 3 Bi-S bonds in the 3.04 – 3.06 Å region and one at 3.4 Å for Bi1, 2 bonds with 2.97 Å distance and 2 bonds with 3.32 Å distance for Bi2. Thus, Bi-S first neighbor distances in the 2.9 – 3.3 Å region seem to be realistic.

The coordination number of Bi atoms is also affected by the long bonds. The $N_{\text{BiS}}$ coordination numbers presented in Table 4 were calculated up to 2.95 Å. The validity of Mott’s rule was tested using the coordination constraint up to this value. Taking into account the long Bi-S pairs as well, the coordination number of Bi atoms can be higher than 3.

A similar effect was observed in Ge-Sb-S glasses [25, 74], where long Sb-S bond distances were present.

### *4.6 The quaternary $Ge_{21}Bi_6Sb_{10}S_{63}$ glass*

The experimental curves of the $Ge_{21}Bi_6Sb_{10}S_{63}$ glass can be fitted using a model in which only Ge-S, Bi-S, and Sb-S bonds are allowed. The quality of the fits is acceptable. The coordination numbers in the free (unconstrained) model match Mott’s values within 15%. The experimental data can be fitted with the constrained model as well, in which $N_{\text{Ge}} = 4$, $N_{\text{Bi}} = 3$, and $N_{\text{Sb}} = 3$ constraints are used. The uncertainty of the coordination numbers is rather high. Since in this case there are 10 partial pair correlation functions and only four independent experimental data sets, the problem is strongly under-determined, and the PPCFs are only partly separable. This effect is more pronounced in the 3 – 4 Å region. The shape of $g_{\text{BiS}}(r)$ seems to be ‘more covalent’: after the main peak, a small shoulder can be seen around 3 Å, which is followed by a deep minimum, in contrast to the ternary glasses, where $g_{BiS}(r)$ doesn’t reach zero. However, in the 2.8 – 3.3 Å region, the $g_{SbS}(r)$ curve has non-zero values, which are more pronounced if the long Bi-S pairs (which have a distance higher than 2.9 Å) are forbidden. Some pair distances should be in the 2.8 – 3.3 Å region, similarly to the case of the ternary glasses. Dedicated simulation runs were carried out, in which the non-Ch – non-Ch bonds were allowed one by one in this region. This extra degree of freedom results in only a few percent better fits and only a low coordination number (below the typical uncertainty limit). The weights of these partials in the neutron and X-ray structure factors are quite low, see Figs. 1, 2 making this result very uncertain. It can only be stated that some bonds have to be in the 2.8 – 3.3 Å region, which can be long Bi-S or Sb-S bonds as well as Sb-Sb or Bi-Sb bonds.

## 5. Conclusion

Thermal stability and structure of Ge-Bi-S and Ge-Bi-Sb-S glasses were investigated by DSC, Raman spectroscopy, neutron and X-ray diffraction and EXAFS measurements at the Ge and Sb K edges, and Bi $L_3$ edge. Thermal analysis showed a non-monotonic evolution of fragility within the Ge-Bi-S system, with the Bi-rich $Ge_{20}Bi_{17}S_{63}$ glass exhibiting the strongest liquid behavior and the lowest fragility index. These results indicate significant composition dependent changes in network organization and provide evidence for an increasing participation of Bi in the glass structure at high concentrations.

Raman spectroscopy revealed that the Ge-S framework remains the dominant structural motif throughout the studied compositional range, with progressive modifications of the local bonding environment induced by Bi and Sb incorporation.

The atomic scale structure of Ge-Bi-S and Ge-Bi-Sb-S glasses was investigated by neutron and X-ray diffraction and EXAFS measurements at the Ge and Sb K edges, and Bi $L_3$ edge. Experimental data sets were fitted simultaneously by the RMC simulation method. The data sets can be fitted using only Ge-S, Bi-S, Sb-S, and, in the case of $Ge_{22}Bi_6S_{72}$ and $Ge_{20}Bi_{12}S_{68}$ glasses, S-S bonds. It shows that the chemically ordered network model can be applied to these glasses. The coordination numbers of the constituent atoms are close to their ‘Mott’s value’: $N_{\mathrm{Ge}} = 4$, $N_{\mathrm{Bi}} = 3$, $N_{\mathrm{Sb}} = 3$, $N_{\mathrm{S}} = 2$. In both the ternary and quaternary glasses, there are correlations in the 2.8 – 3.3 Å region, belonging most likely to long Bi-S distances.

## Acknowledgment

We thank Diamond Light Source (United Kingdom) for access to beamline I12-JEEP (cm37256-2) that contributed to the results presented here. The neutron diffraction experiments were performed with the approval of the Neutron Scattering Program Advisory Committee of MLF of J-PARC (Proposal Number 2023A0104). We acknowledge the European Synchrotron Radiation Facility (ESRF, Grenoble, France) for provision of beamtime. Ge X-ray absorption measurements were performed at the BM23 beamline during the experiment IH-MA-728 (DOI: 10.15151/ESRF-ES-2238114442). Sb K-edge measurements were carried out at the ID24-DCM beamline within the BLC-16685 proposal. We thank Davide Salusso, Kirill Lomachenko and Olivier Mathon from the BM23 and ID24 beamlines for their assistance during the experiments. The help of E. Welter and S. Levcenco (Petra, Hamburg) during EXAFS beamtime no. I-20241099 EC is greatly acknowledged. The authors gratefully acknowledge the financial support provided by the CNRS 80|PRIME program. The authors also thank the SIR – Infrared and Raman Spectroscopy platform of the ScanMAT core facility (CNRS, 2025) for its technical support.

# Tables

**Table 1** Compositions and densities of the investigated glasses.

| Composition | Density [g/cm$^3$] | Number density [atoms/ Å$^3$] | S rich / poor | Experimental data sets |
|---|---|---|---|---|
| $Ge_{20}Bi_{17}S_{63}$ | 4.21 | 0.03609 | Slightly S-poor | ND, XRD, Ge, Bi EXAFS |
| $Ge_{20}Bi_{12}S_{68}$ | 3.66 | 0.03589 | S-rich | ND, XRD, Ge, Bi EXAFS |
| $Ge_{22}Bi_{6}S_{72}$ | 3.04 | 0.03698 | S-rich | ND, XRD, Ge, Bi EXAFS |
| $Ge_{21}Bi_{6}Sb_{10}S_{63}$ | 3.57 | 0.03573 | Slightly S-poor | ND, XRD, Bi, Sb EXAFS |

**Table 2** Applied minimal interatomic distances [in Å]

| Ge-Ge, Ge-Bi | Ge-Sb | Bi-Bi, Bi-Sb | Ge-S | Bi-S | S-S | Sb-Sb | Sb-S |
|---|---|---|---|---|---|---|---|
| 3.25 | 3.15 | 3.65 | 2.05 | 2.45 | 1.95/2.95 | 3.35 | 2.35 |

**Table 3** Glass transition temperatures and fragility indices of the investigated glasses. The values for the Bi-free reference glass ($Ge_{21}Sb_{11}S_{68}$) are also shown.

| Composition | $T_g$ [°C] | $m$ |
|---|---|---|
| $Ge_{22}Bi_{6}S_{72}$ | 267 | 30.76 |
| $Ge_{20}Bi_{12}S_{68}$ | 290 | 36.63 |
| $Ge_{20}Bi_{17}S_{63}$ | 292 | 18.77 |
| $Ge_{21}Bi_{6}Sb_{10}S_{63}$ | 286 | 25.50 |
| $Ge_{21}Sb_{11}S_{68}$ | 261 | 21.60 |

**Table 4** Coordination numbers obtained in unconstrained simulations (free model). The upper limits of the coordination number calculations are also shown [in Å]. The uncertainties of the numbers are shown in parentheses.

| | $Ge_{20}Bi_{17}S_{63}$ | $Ge_{20}Bi_{12}S_{68}$ | $Ge_{22}Bi_{6}S_{72}$ | $Ge_{21}Bi_{6}Sb_{10}S_{63}$ |
|---|---|---|---|---|
| Ge-S (2.45) | 3.8 (-0.15 +0.4) | 3.65 (-0.2 +0.55) | 3.6 (-0.2 +0.5) | 3.4 (-0.15 +0.8) |
| S-Ge (2.45) | 1.2 (-0.05 +0.15) | 1.05 (-0.05 +0.2) | 1.1 (-0.05 +0.15) | 1.15 (-0.05 +0.25) |
| Bi-S (2.95) | 3.1 (-0.4 +0.2) | 2.75 (-0.2 +0.4) | 2.7 (-0.4 +0.6) | 3.2 (-0.7 +0.5) |
| S-Bi (2.95) | 0.85 (-0.1 +0.05) | 0.5 (± 0.05) | 0.25 (± 0.05) | 0.3 (± 0.05) |
| Sb-S (2.75) | - | - | - | 2.9 (-0.2 +0.5) |
| S-Sb (2.75) | - | - | - | 0.45 (-0.05 +0.1) |
| S-S (2.15) | - | 0.55 (-0.55 +0.25) | 0.5 (-0.5 +0.3) | - |
| S total ($N_S$) | 2.05 (± 0.1) | 2.1 (-0.4 +0.2) | 1.85 (-0.45 +0.2) | 1.9 (-0.05 +0.25) |

**Table 5** Nearest neighbor distances [in Å] obtained for the free model. The uncertainties are about 0.02 – 0.03 Å.

| | Ge-S | Bi-S | Sb-S | S-S |
| --- | --- | --- | --- | --- |
| $Ge_{20}Bi_{17}S_{63}$ | 2.22 | 2.65 | | |
| $Ge_{20}Bi_{12}S_{68}$ | 2.23 | 2.64 | | 2.07 |
| $Ge_{22}Bi_{6}S_{72}$ | 2.23 | 2.62 | | 2.07 |
| $Ge_{21}Bi_{6}Sb_{10}S_{63}$ | 2.22 | 2.6 | 2.45 | |

# Figures

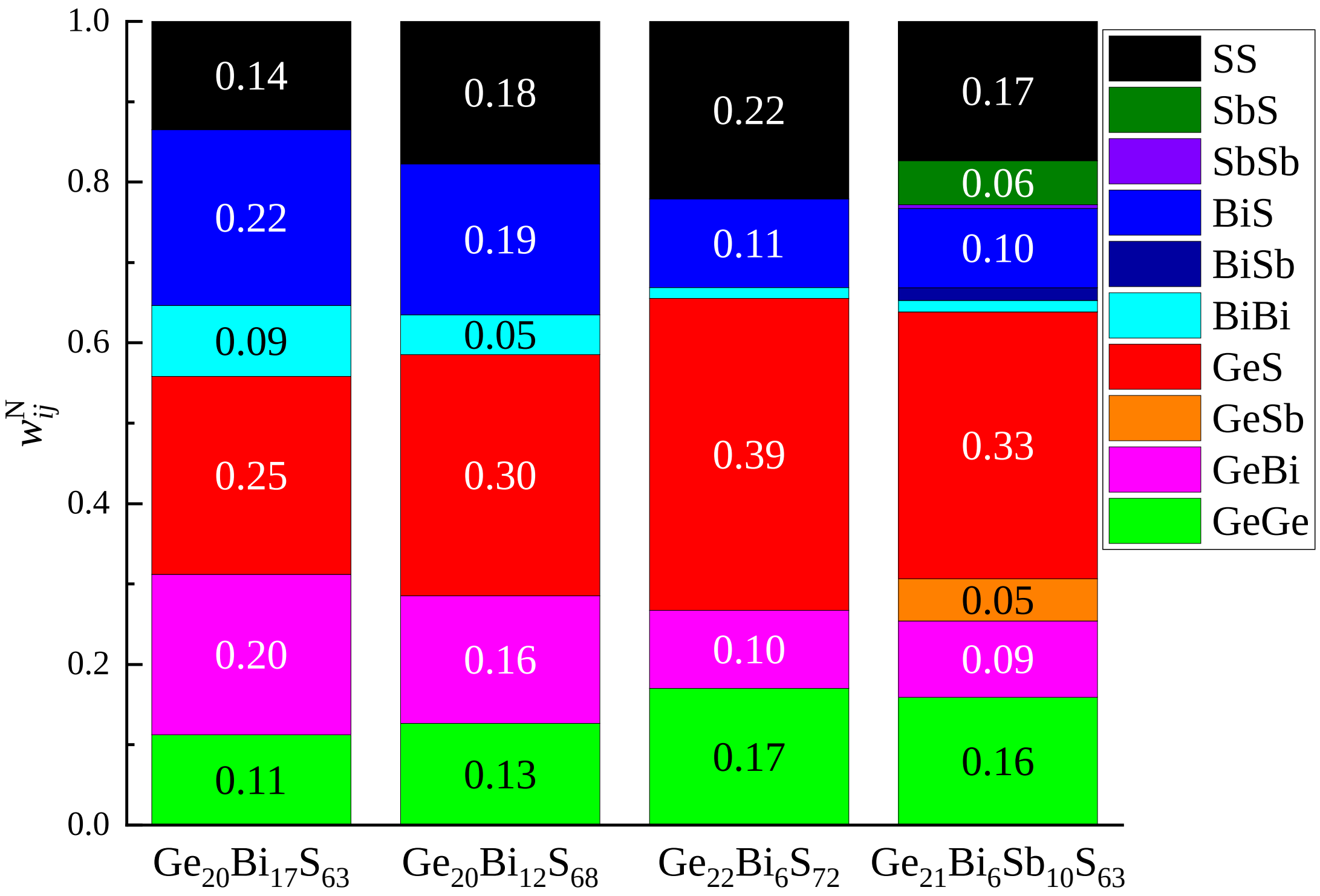

**Figure 1** Neutron scattering weights ($w_{ij}^{N}$) of the investigated glasses used for the calculation of the ND total structure factors.

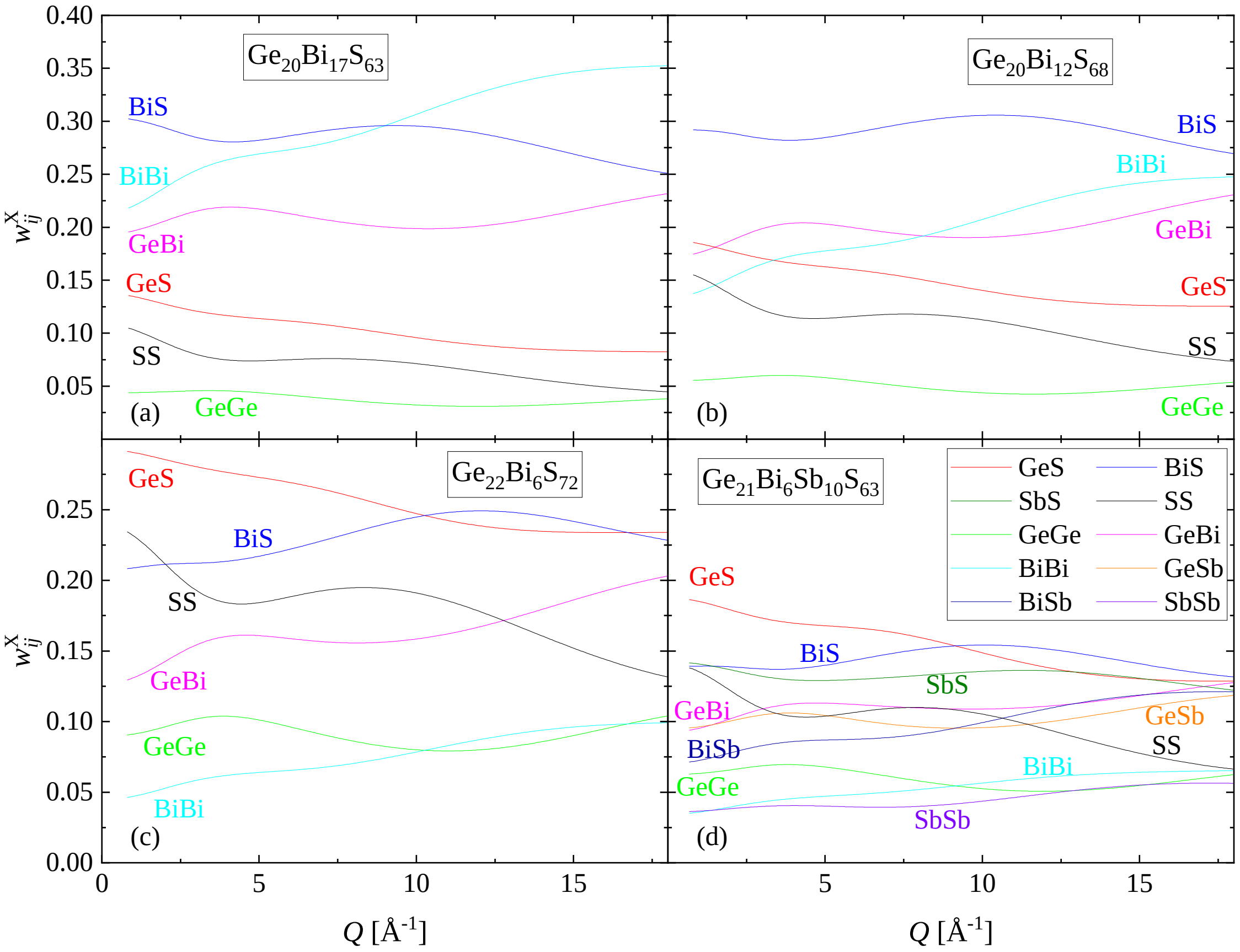

**Figure 2** X-ray diffraction weights ($w_{ij}^{X}$ ($Q$) of the partial structure factors of (a) $Ge_{20}Bi_{17}S_{63}$, (b) $Ge_{20}Bi_{12}S_{68}$, (c) $Ge_{22}Bi_6S_{72}$, and (d) $Ge_{21}Bi_6Sb_{10}S_{63}$ glasses.

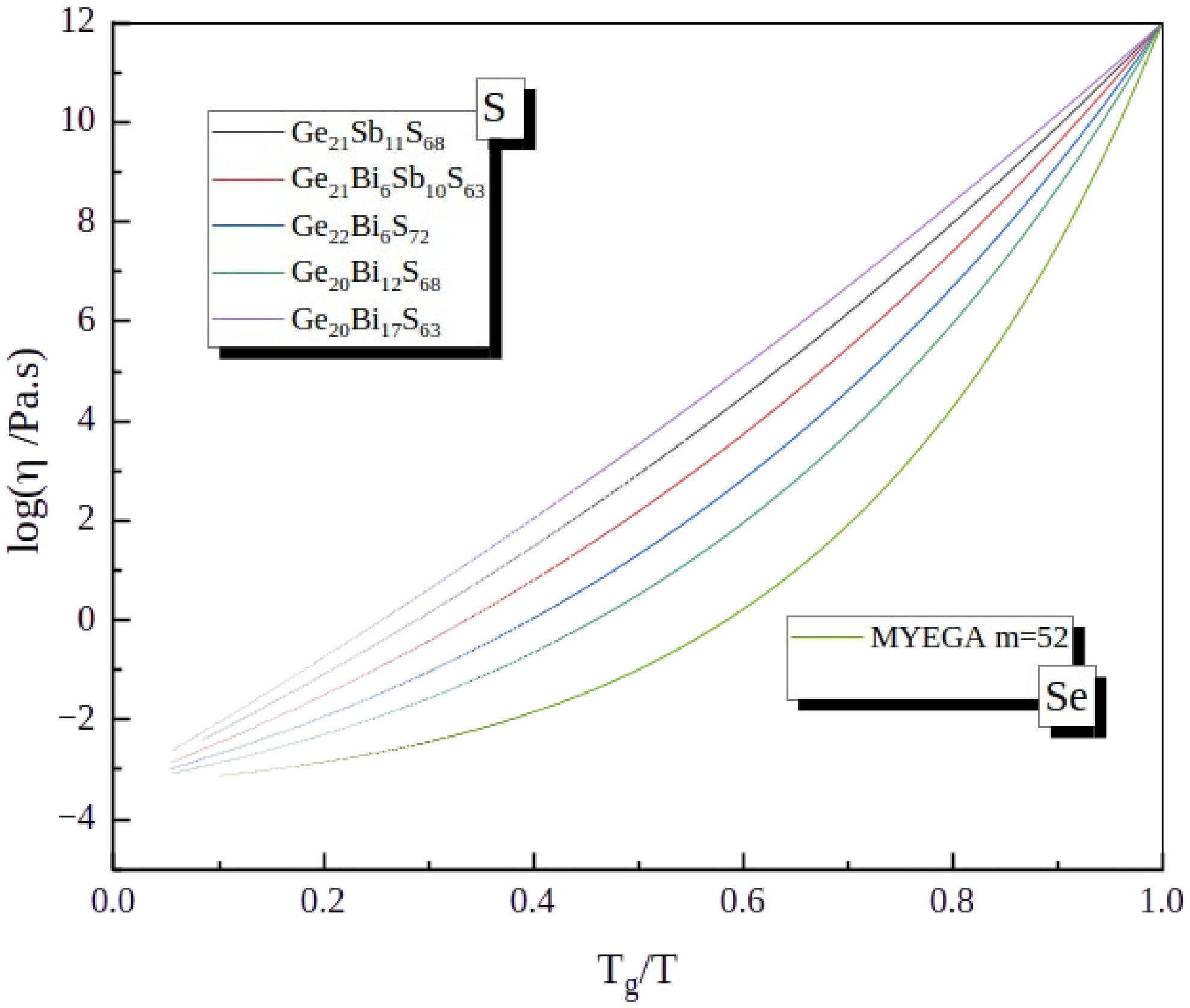

**Figure 3** Viscosity–temperature dependences of Ge–Sb–S, Ge–Bi–Sb–S and Ge–Bi–S sulfide glasses calculated using the MYEGA model, compared with the reference MYEGA curve for selenium glass ($m$ = 52), reproduced from Ref. [59].

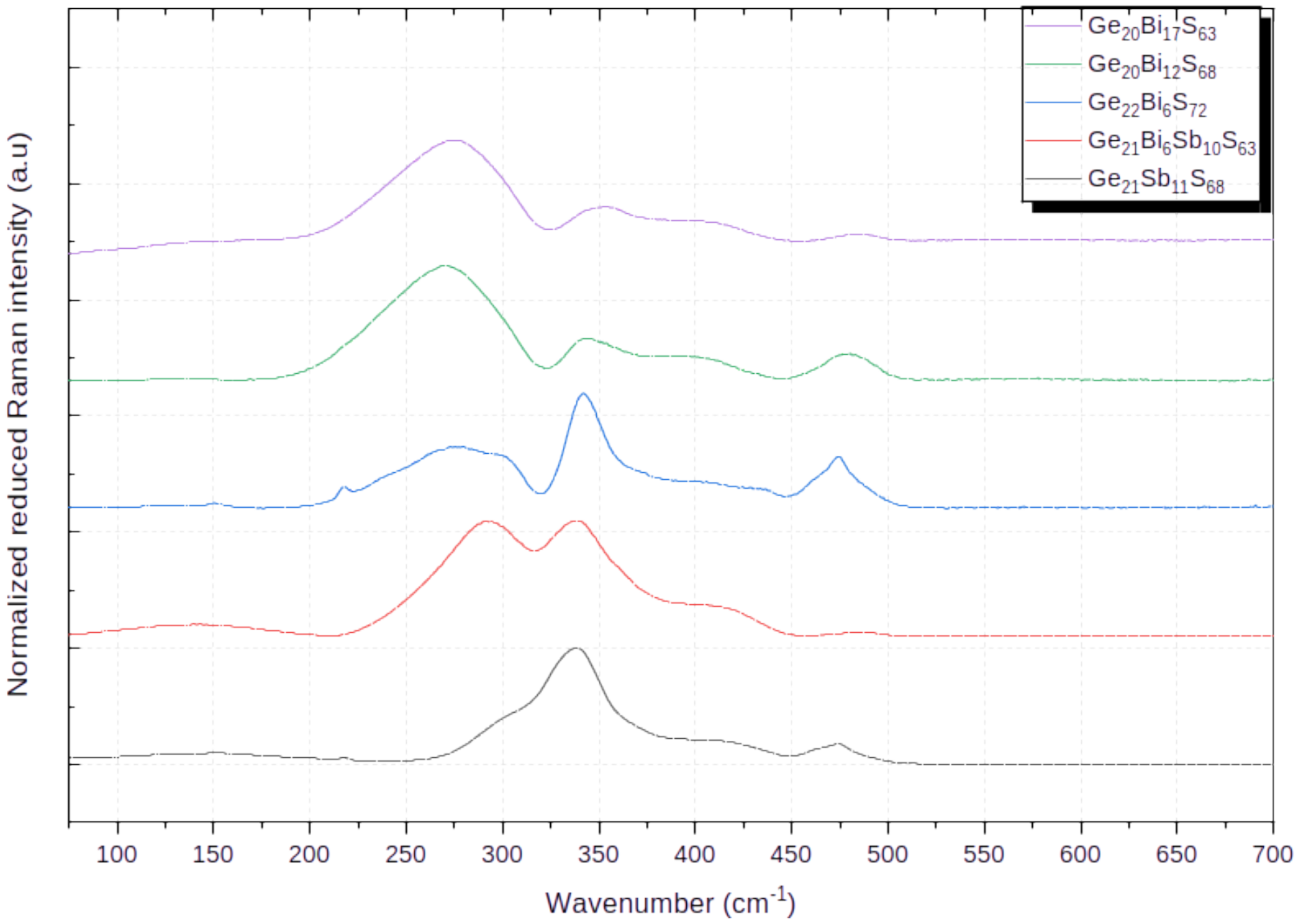

**Figure 4** Reduced Raman spectra of the $Ge_{22}Bi_6S_{72}$, $Ge_{20}Bi_{12}S_{68}$, $Ge_{20}Bi_{17}S_{63}$, $Ge_{21}Bi_6Sb_{10}S_{63}$, and $Ge_{21}Sb_{11}S_{68}$ glasses.

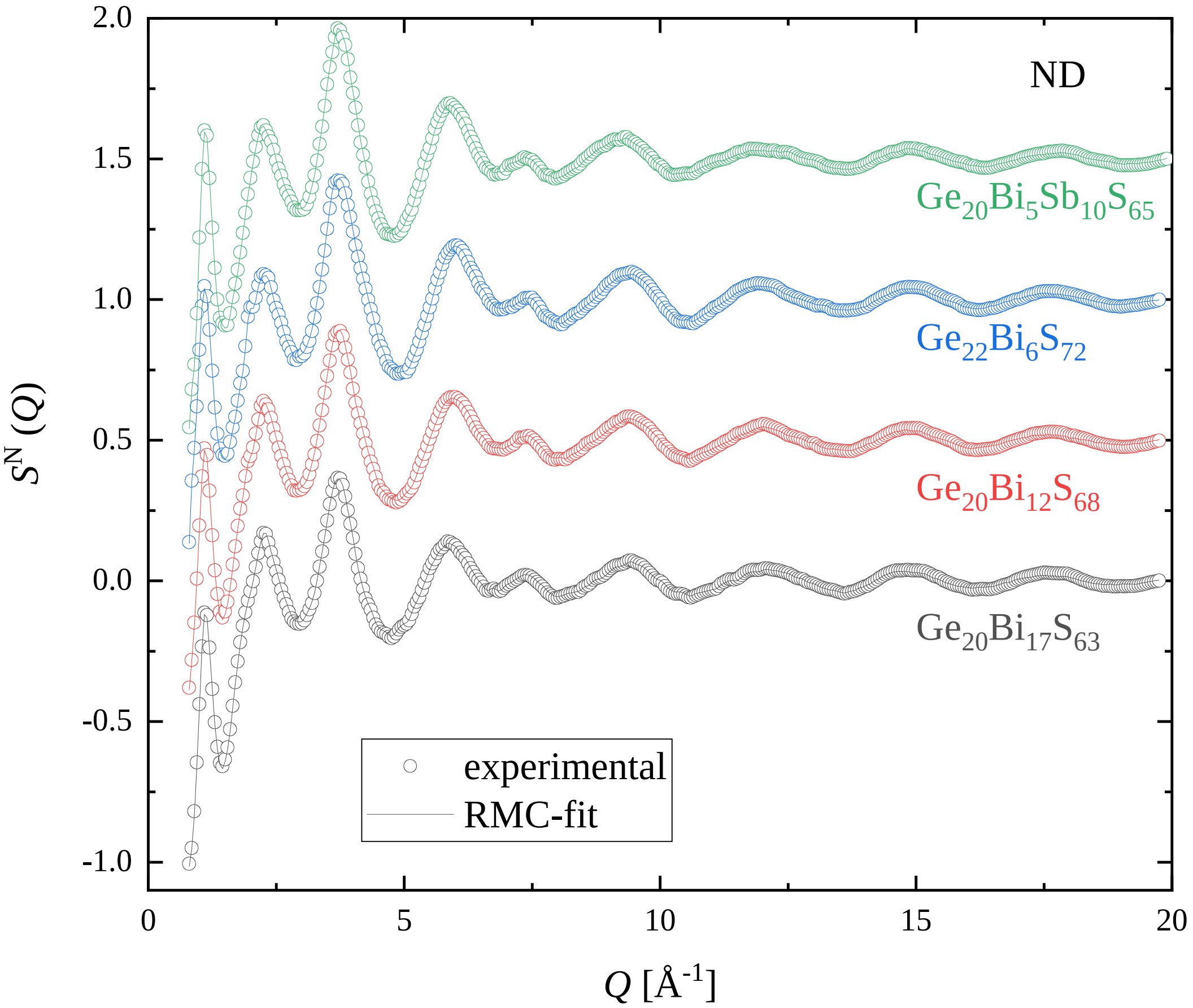

**Figure 5** ND structure factors of the investigated glasses (symbols) and fits obtained in RMC simulations (solid lines) for the free models. (The curves are shifted to improve clarity.)

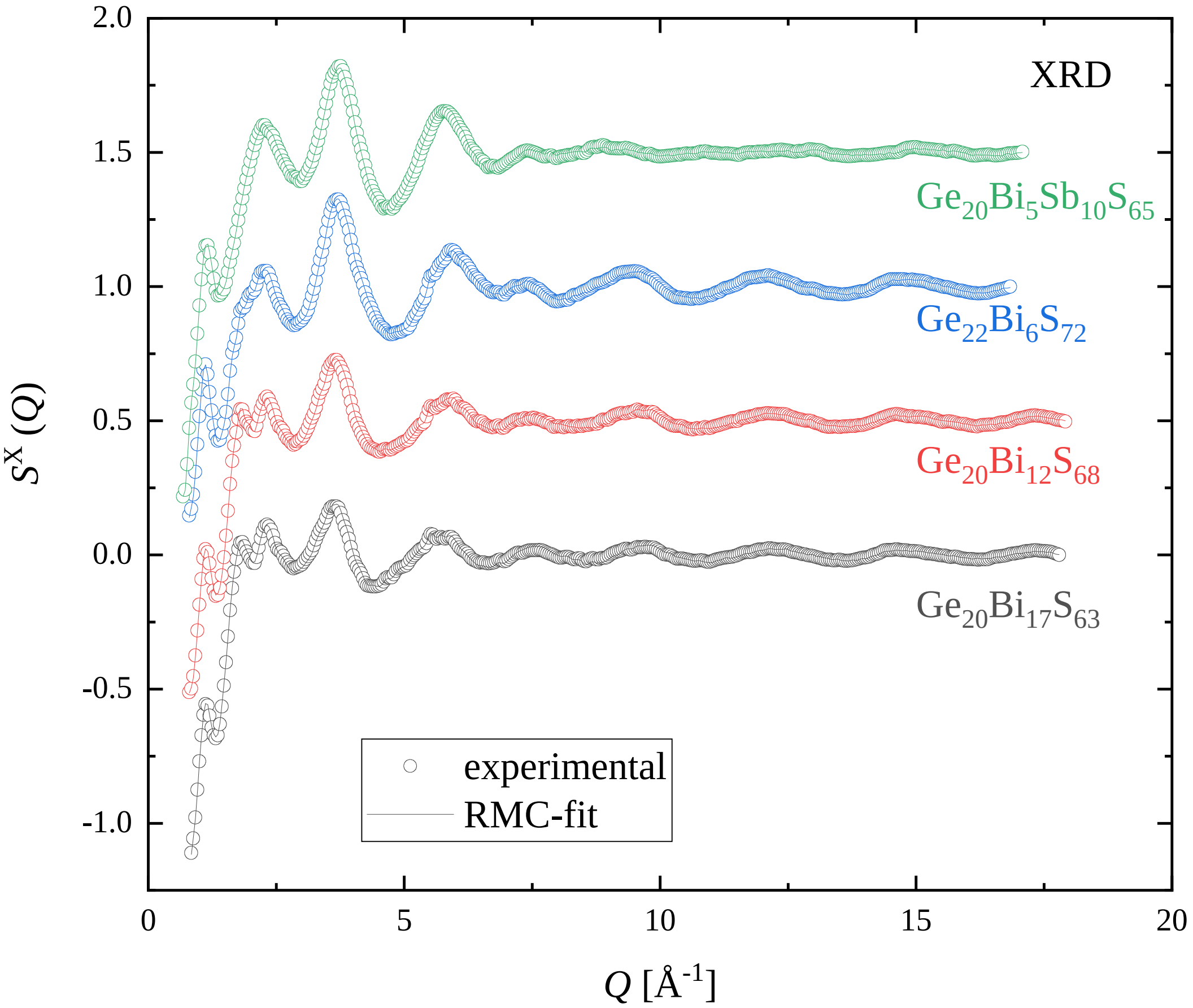

**Figure 6** XRD structure factors of the investigated glasses (symbols) and fits obtained in RMC simulations (solid lines) for the free models. (The curves are shifted to improve clarity.)

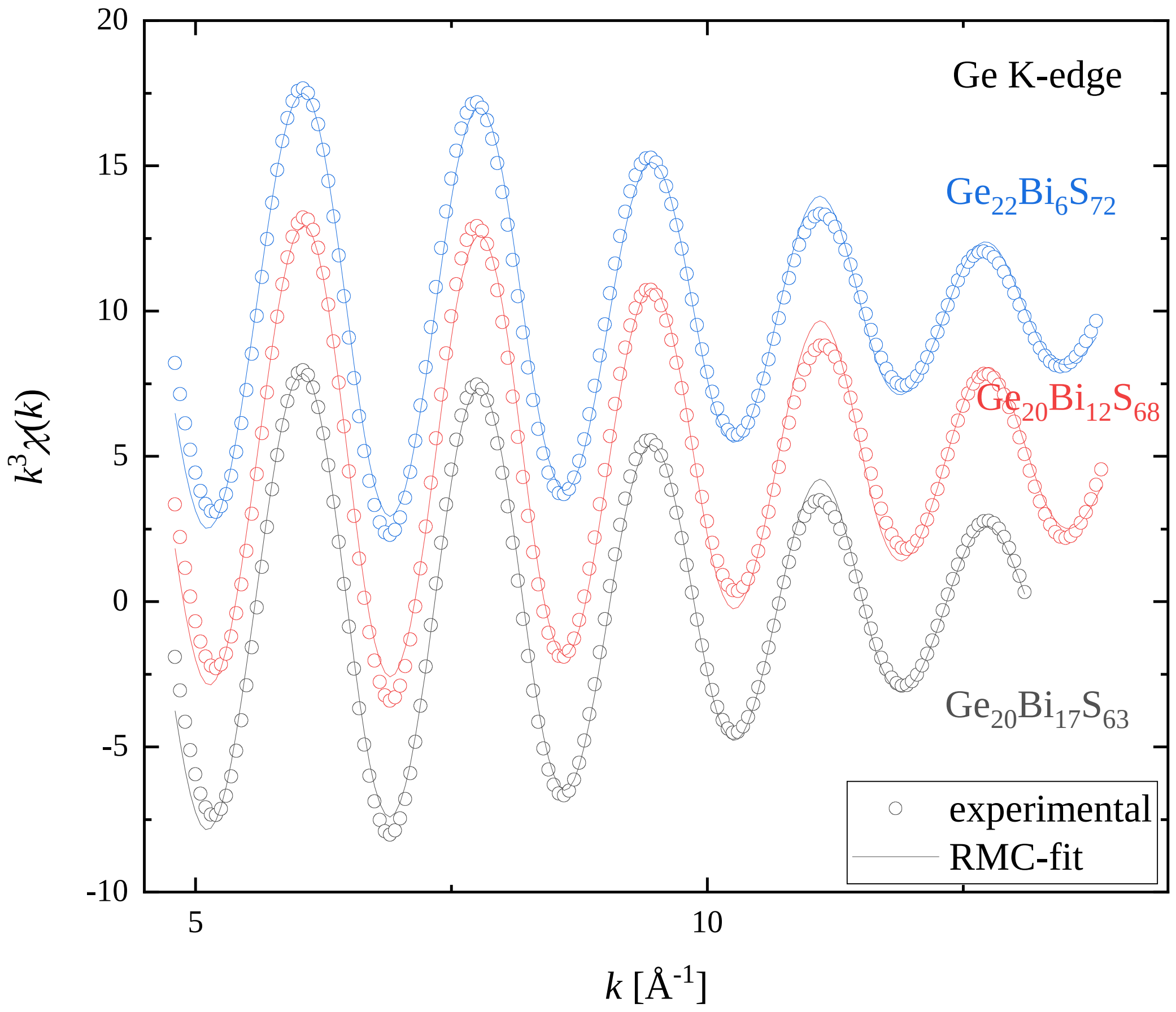

**Figure 7** $k^3$-weighted, filtered Ge K-edge EXAFS spectra of the investigated glasses (symbols) and fits obtained in RMC simulations (solid lines) for the free models. (The curves are shifted to improve clarity.)

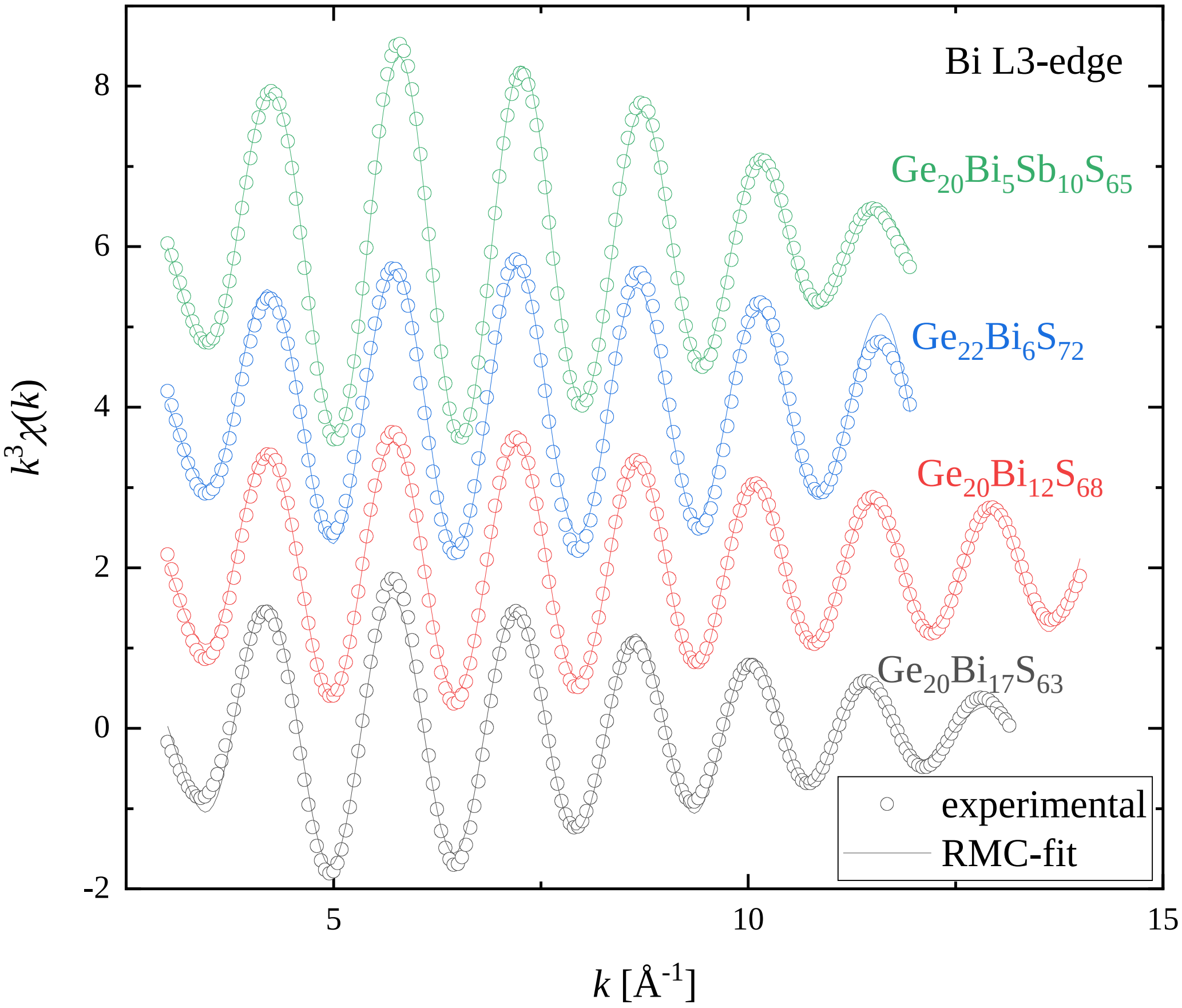

**Figure 8** $k^3$-weighted, filtered Bi $L_3$-edge EXAFS spectra of the investigated glasses (symbols) and fits obtained in RMC simulations (solid lines) for the free models. (The curves are shifted to improve clarity.)

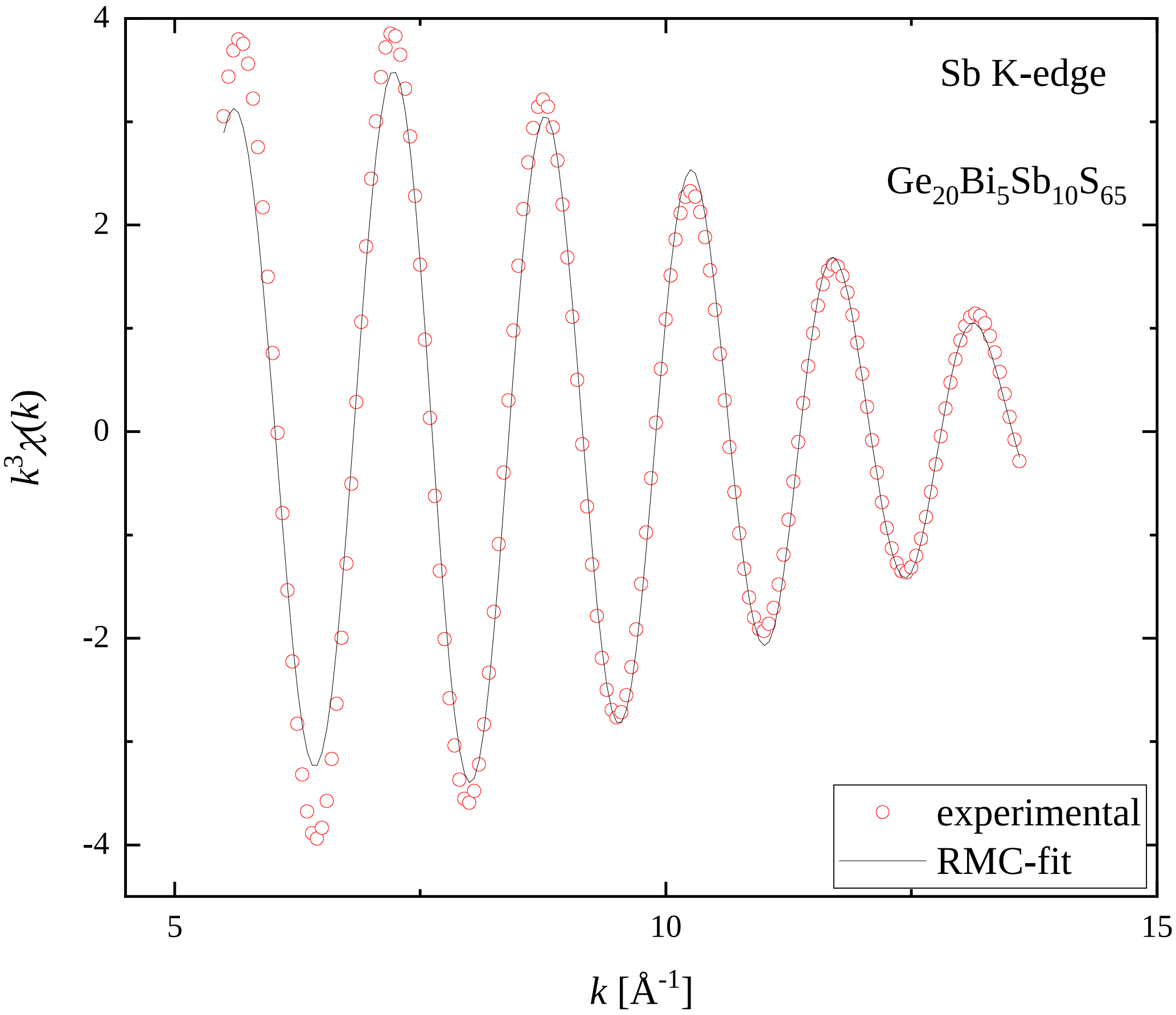

**Figure 9** $k^3$-weighted, filtered Sb K-edge EXAFS spectra of $Ge_{21}Bi_6Sb_{10}S_{63}$ glass (symbols) and fit obtained in RMC simulation (solid lines) for the free model.

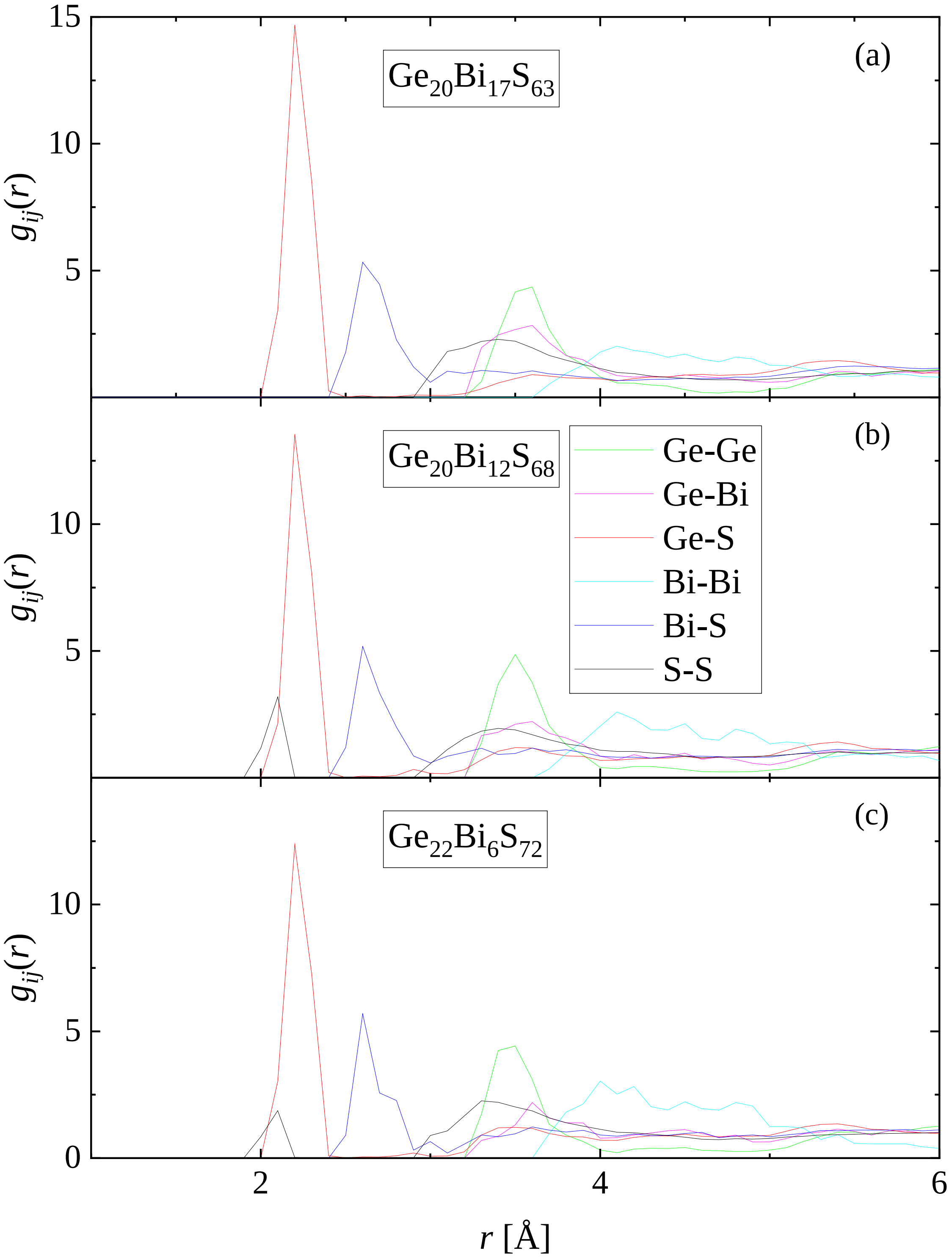

**Figure 10** Partial pair correlation functions of the (a) $Ge_{20}Bi_{17}S_{63}$, (b) $Ge_{20}Bi_{12}S_{68}$, and (c) $Ge_{22}Bi_{6}S_{72}$ glasses for the free model.

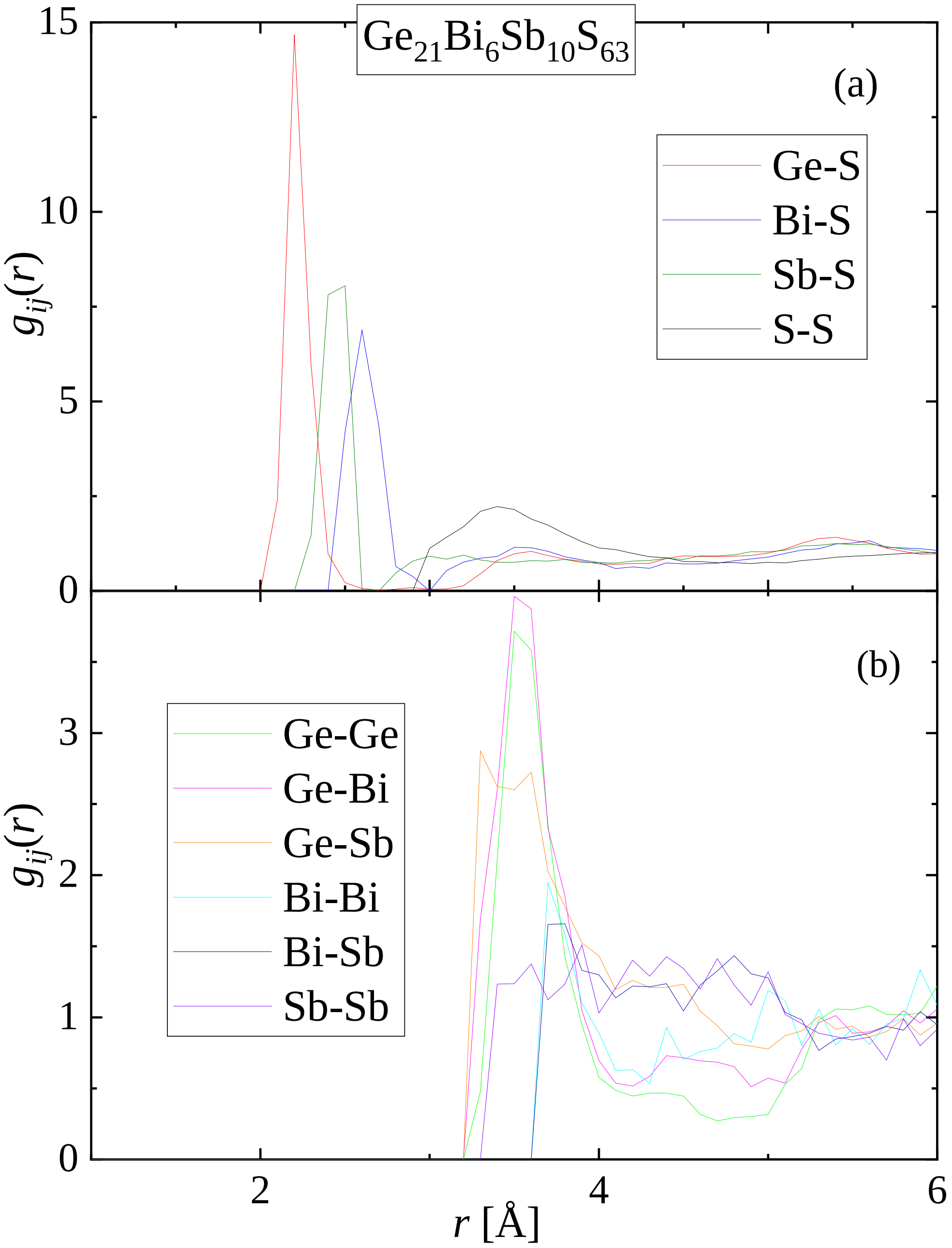

**Figure 11** Partial pair correlation functions of the $Ge_{21}Bi_6Sb_{10}S_{63}$ glass for the free model. ((a) S-related PPCFs, (b) non-S – non S partials.)

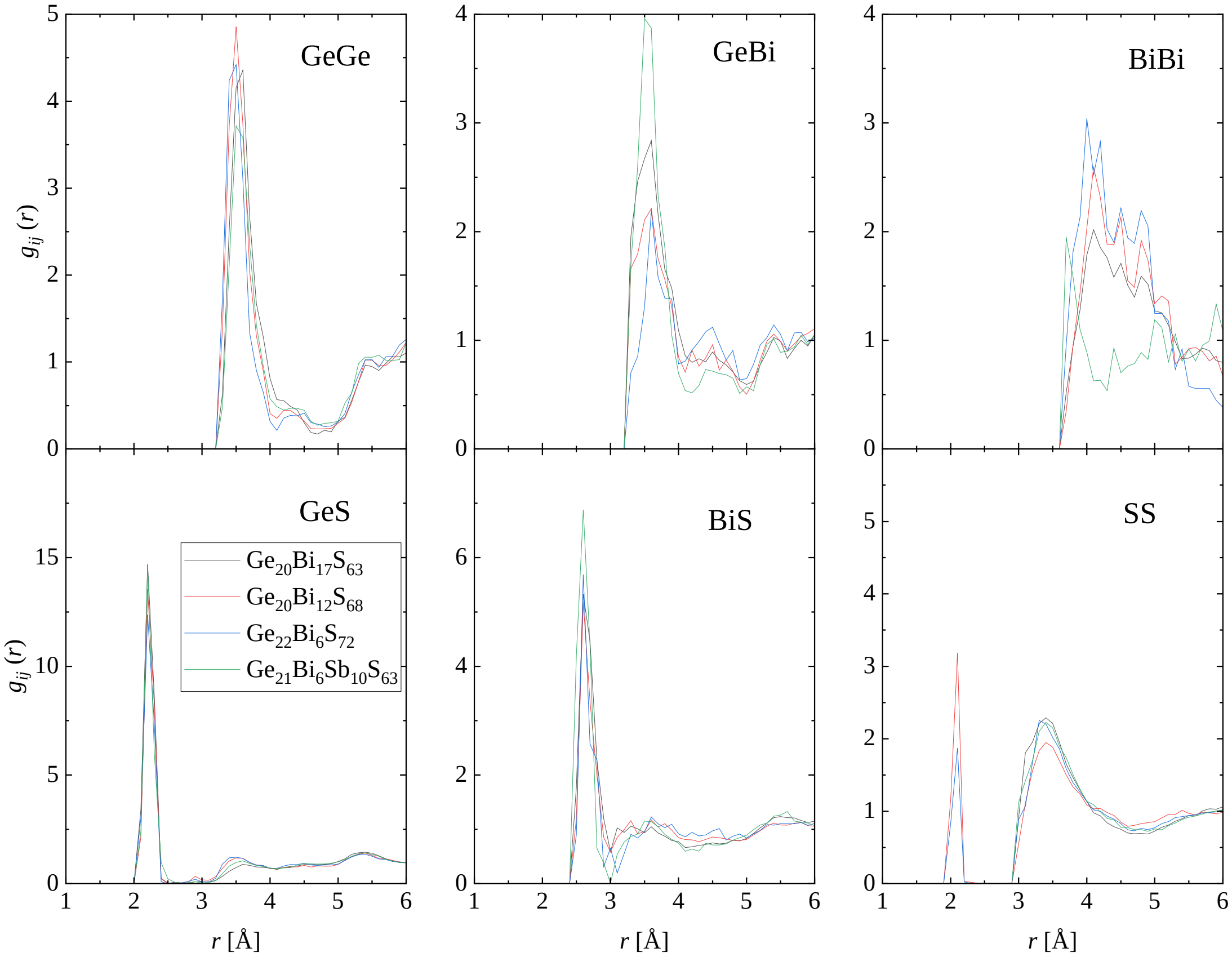

**Figure 12** Comparison of the partial pair correlation functions of different compositions (for the free model).